\documentclass[10pt,conference]{IEEEtran}
\IEEEoverridecommandlockouts
\usepackage{cite}
\usepackage{amsmath,amssymb,amsfonts}
\usepackage{algorithmic}
\usepackage{graphicx}
\usepackage{textcomp}
\usepackage{xcolor}
\def\BibTeX{{\rm B\kern-.05em{\sc i\kern-.025em b}\kern-.08em
    T\kern-.1667em\lower.7ex\hbox{E}\kern-.125emX}}

\usepackage[T1]{fontenc}
\usepackage{booktabs}
\usepackage{balance}
\usepackage[hidelinks]{hyperref}
\usepackage{tikz}
\usetikzlibrary{arrows.meta,positioning}
\usepackage{tabularx}

\usepackage{listings}

\definecolor{diffdelete}{HTML}{B42318}
\definecolor{diffadd}{HTML}{157F3B}

\lstdefinelanguage{MigrationDiff}{
  morecomment=[f][\color{diffdelete}]-,
  morecomment=[f][\color{diffadd}]+
}
\lstdefinestyle{migration}{
  language=MigrationDiff,
  basicstyle=\footnotesize\ttfamily,
  columns=fullflexible,
  keepspaces=true,
  showstringspaces=false,
  backgroundcolor=\color{black!3},
  frame=single,
  rulecolor=\color{black!20},
  captionpos=b
}

\newcommand{\tool}{SOVA-Q}
\newcommand{\unk}{\textsc{unknown}}

\begin{document}

\title{Don't Trust, Certify: Neuro-Symbolic Triage of\\
Quantum-Vulnerable Cryptography}

\author{\IEEEauthorblockN{Lei Zhang}
\IEEEauthorblockA{\textit{Information Systems} \\
\textit{University of Maryland, Baltimore County}\\
Maryland, USA \\
leizhang@umbc.edu}
}

\maketitle

\begin{abstract}

Fault-tolerant quantum computers running Shor's algorithm threaten widely deployed RSA and elliptic-curve cryptography. Migrating affected software to post-quantum cryptography requires identifying which source occurrences need modification and which can be dismissed. We propose \mbox{SOVA-Q}, a neuro-symbolic triage method that separates semantic review from dismissal authority: heuristics and large language model (LLM) roles propose interpretations, while source-based verification authorizes removal. On 602 historical occurrences in Python, Java, and JavaScript, \mbox{SOVA-Q} retains 297 of 298 reference positives. Relative to the single-LLM baseline, recall rises from 88.59\% to 99.66\% and F1 from 66.17\% to 70.55\%. Across four LLMs, replaying identical role judgments with source-obligation dismissal improves F1 by 3.96--4.66 percentage points. A separate C++ feasibility pilot comprises 36 component and 16 configuration questions. The symbolic layer requires no additional LLM requests over the multi-agent baseline. These emerging results support source-verified triage and motivate broader checking contracts and reviewed migration changes.

\end{abstract}


\section{Introduction}

A fault-tolerant quantum computer with Shor's algorithm will threaten widely used RSA, Diffie-Hellman and elliptic-curve cryptography~\cite{shor1999polynomial,zhang2020quantum}. In the U.S., the National Institute of Standards and Technology (NIST) standardized Post-Quantum Cryptography (PQC) as ML-KEM, ML-DSA and SLH-DSA in 2024~\cite{fips203,fips204,fips205}, and its draft transition plan proposes deprecation and eventual disallowance of quantum-vulnerable public-key algorithms~\cite{nistir8547}. Commercial National Security Algorithm Suite 2.0 (CNSA~2.0) sets a shorter schedule for national-security systems~\cite{cnsa20}, and the National Security Memorandum (NSM-10) directs federal agencies to inventory quantum-vulnerable cryptography~\cite{nsm10}. Because of ``harvest-now-decrypt-later'' attacks, the migration clock started before any cryptographically relevant quantum computer exists.

Migration from classical encryption to PQC is a software engineering problem, and \emph{discovery}---finding what must change---is its first and least automated phase~\cite{naether2024slr}. Listing~\ref{lst:noise-migration} shows a concrete example of replacing X25519 with ML-KEM-768 in NoisePQC++~\cite{ahmed2026noisepqc}, which is not a parameter swap: Diffie-Hellman key agreement becomes an encapsulate/decapsulate exchange, so every site performing the operation must be found and rewritten. Organizations must establish this visibility before they can prioritize exposure~\cite{zelenovic2026discovery}; cryptographic bills of materials (CBOMs) standardize how findings are recorded~\cite{hess2026cbom} without saying how they are produced, and a recent vision paper frames the problem as an open agenda~\cite{zhang2026vision}.

\begin{lstlisting}[
  style=migration,
  float=t,
  basicstyle=\ttfamily\scriptsize,
  aboveskip=2pt, belowskip=0pt,
  caption={Illustrative X25519 to ML-KEM-768 migration in NoisePQC++.},
  label={lst:noise-migration}
]
- Dh kex(X25519);
+ Dh kex(M768);
  auto alice = kex.GenerateKeypair();
- auto bob = kex.GenerateKeypair();
- auto ss_b = kex.DH(bob.private_key, alice.public_key);
- auto ss_a = kex.DH(alice.private_key, bob.public_key);
+ auto [ct, ss_b] = kex.Encapsulate(alice.public_key);
+ auto ss_a = kex.Decapsulate(alice.private_key, ct);
\end{lstlisting}

Our initial lexical inventory of five software repositories from~\cite{shaw2026auditing} yields 6{,}782 candidates, motivating triage before manual review. However, lexical- and pattern-based scanners can over-approximate because a match alone may not distinguish a key-establishment call from a comment, a test or a hash. The state of the art therefore pairs a lexical scanner with a large language model (LLM)~\cite{shaw2026auditing} or votes across heterogeneous LLMs~\cite{hirsch2026packages}. LLM-authorized dismissal risks removing migration-relevant findings from review, whereas a false alarm adds review effort. Studies of LLM alert adjudication show that false-alert reduction can miss true bugs~\cite{du2026industry,du2025llm4pfa}, while crypto-specific evaluations investigate external validation of model verdicts~\cite{xia2025beyond}.

We study source-code triage for PQC migration, determining which candidate sites remain for review before cryptographic replacements are implemented. Our focus is reducing the risk of
incorrectly dismissing migration-relevant code. In \tool{} (Source-Obligation Verification of Alerts for Quantum-threat analysis), heuristic filters and three role-based LLM reviewers may propose dismissals, but a separate source checker determines whether those proposals satisfy the declared verification contracts. Only successful source verification authorizes dismissal; unverified negative consensus retains the candidate for review. We evaluate \tool{} on six repositories through four research questions (RQs).

Our contributions are threefold: (1)~a dismissal authority implemented through source-obligation contracts for Python, Java and C++; (2)~an evaluation of 602 historical occurrences in five repositories and a 52-question NoisePQC++ feasibility pilot, including comparisons against four baselines over four LLMs; and (3)~an analysis of retained workload, unresolved decisions and cost-benefit that motivates broader checking coverage and further evaluation. Our artifacts are available on Zenodo
(\url{https://doi.org/10.5281/zenodo.23525251}).

\section{Related Work}
\label{sec:related}

\textbf{PQC discovery and migration.} Existing work covers dependency-aware migration~\cite{hasan2024framework,zhang2023making}, executable and mobile-app assessment~\cite{rattanavipanon2024toolchain,strauss2025mobile}, and CBOM-oriented discovery~\cite{bfcbom2026,hidden2026}. There also exist studies of multi-language and multi-library PQC readiness~\cite{mehl2026readiness,ahmed2025survey}. LLM and coding-agent studies evaluate code-fragment migration, interoperability and migration regressions~\cite{pallares2026,alquwayfili2026agents,campbell2026debt}.

\textbf{LLM-based detection and multi-agent review.} Shaw combines static discovery with LLM enrichment~\cite{shaw2026auditing}; Hirsch et al. aggregate LLM judgments of package relevance~\cite{hirsch2026packages}. Erlemann et al. combine knowledge graphs, LLMs and human validation for PQC readiness assessment~\cite{erlemann2026readiness}. CryptoLLM, CryptoScope and Xia et al. investigate LLM-based cryptographic misuse or logic analysis~\cite{baek2024cryptollm,cryptoscope2026,xia2025beyond}. RepoAudit, VulTrial, and VulAgent explore auditing, role interaction, hypothesis validation and false-positive reduction~\cite{guo2025repoaudit,widyasari2026let,wang2026vulagent}.

\textbf{Source validation and symbolic checking.} Classical cryptographic analysis is well established in CrySL and CryptoGuard, whose Application Programming Interface (API) misuse targets differ from quantum-migration replaceability~\cite{kruger2018crysl,rahaman2019cryptoguard}. LLMSAN uses data-flow validation~\cite{wang2024llmsan}, and LLM4PFA uses solver-assisted feasibility~\cite{du2025llm4pfa}. An industrial study examines LLM-based false-positive reduction~\cite{du2026industry}. Methods like Lemur and NESA combine neural proposals with symbolic analysis~\cite{wu2024lemur,wang2026nesa}.

\section{Approach}
\label{sec:approach}

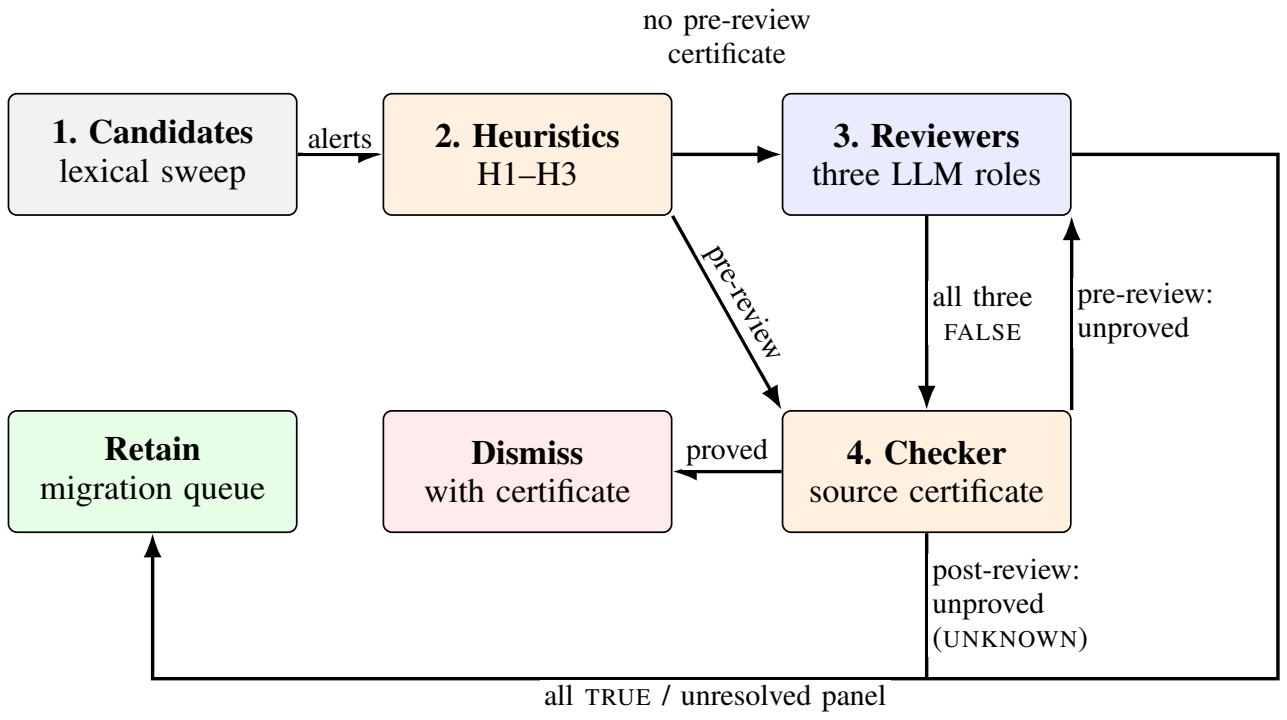
\begin{figure}[t]
\centering
\resizebox{0.95\columnwidth}{!}{%
\begin{tikzpicture}[
  font=\footnotesize,
  box/.style={
    draw,rounded corners=2pt,align=center,
    inner sep=2.5pt,minimum height=10mm,text width=22mm
  },
  neural/.style={box,fill=blue!8},
  sym/.style={box,fill=orange!12},
  arr/.style={-{Latex[length=2mm]},thick},
  lbl/.style={font=\scriptsize,inner sep=1pt,fill=white}
]
\node[box,fill=gray!10] (scan)
  {\textbf{1.\ Candidates}\\lexical sweep};
\node[sym,right=7mm of scan] (filt)
  {\textbf{2.\ Heuristics}\\H1--H3};
\node[neural,right=9mm of filt] (rev)
  {\textbf{3.\ Reviewers}\\three LLM roles};

\node[sym,below=16mm of rev] (chk)
  {\textbf{4.\ Checker}\\source certificate};
\node[box,fill=red!8] (dis) at (filt |- chk)
  {\textbf{Dismiss}\\with certificate};
\node[box,fill=green!10] (ret) at (scan |- chk)
  {\textbf{Retain}\\migration queue};
\coordinate (lane) at ([yshift=-12mm]ret.south);

\draw[arr] (scan) --
  node[above,lbl]{alerts} (filt);
\draw[arr] (filt) --
  node[above=7mm,lbl,align=center]
    {no pre-review\\certificate} (rev);

\draw[arr] (filt.south east) --
  node[above,sloped,lbl]{pre-review} (chk.north west);

\draw[arr] (rev.south) --
  node[right,lbl,align=center]
    {all three\\\textsc{false}} (chk.north);

\draw[arr] (chk.north east) --
  node[right,lbl,align=left]
    {pre-review:\\unproved} (rev.south east);

\draw[arr] (chk.west) --
  node[above,lbl]{proved} (dis.east);

\draw[thick] (chk.south) --
  node[right,lbl,align=left]
    {post-review:\\unproved\\(\unk{})}
  (chk.south |- lane);

\draw[arr] (rev.east) -- ++(17mm,0) |-
  node[pos=0.75,below,lbl]
    {all \textsc{true} / unresolved panel}
  (lane) -- (ret.south);
\end{tikzpicture}%
}
\caption{\tool{} pipeline. The same checker handles both
source-verification routes. An unproved pre-review obligation
proceeds to the panel; an unproved post-review obligation retains
\unk{}. Unresolved panels include disagreement, explicit \unk{},
and incomplete review. Only a certificate authorizes dismissal.}
\label{fig:arch}
\end{figure}

\begin{table}[t]
\caption{Implemented source-obligation contracts.}
\label{tab:contracts}
\centering
\footnotesize
\setlength{\tabcolsep}{3pt}
\begin{tabularx}{\columnwidth}{@{}>{\raggedright\arraybackslash}p{0.30\columnwidth}
                                   >{\raggedright\arraybackslash}X@{}}
\toprule
Contract family & Checked fact and rejection boundary \\
\midrule
Python lexical / API &
Exact comment/doc sites; supported imports, aliases,
help/diagnostic literals and bounded local uses \\

Python unreachable occurrence &
Matched statement unreachable in supported loop-free code;
integer, Boolean and string constraints checked with Z3 \\

Python local literal &
No-escape uses; warning literals with exact
standard-library bindings and permitted categories \\

Java full-comment line &
All matches and all non-whitespace line content are comment
trivia; reject unsupported parsing or Unicode escapes \\

Java Digest wrapper &
Complete supported method; resolved field types and permitted
Digest operations under a hashed interface/effect contract \\

C++ comments / diagnostic text &
Exact comment/output/exception sites, including stored description
strings with checked initialization, copy paths and output-only uses;
every required bundle member must be covered \\

C++ hash / value / byte effects &
Complete supported functions with checked types and allowed operations;
hash-size queries require a declared library-behavior assumption \\

C++ byte-vector copy &
Const return-by-value of a \texttt{std::vector<std::uint8\_t>}
member under declared allocator/lifetime assumptions \\
\bottomrule
\end{tabularx}
\end{table}

\tool{} is a four-stage pipeline (Fig.~\ref{fig:arch}).

\textbf{Stage 1: candidate generation.} A lexical sweep emits candidates identified by repository, path, line, and algorithm category, with a bounded context radius and declared path exclusions. It is deliberately over-approximate and so bounds whole-pipeline discovery recall---a candidate does not mean evidence of quantum vulnerability.

\textbf{Stage 2: heuristic filtering (H1--H3).} Three rule-based filters (over Python, Java, JavaScript, and C++) identify potential non-operational mentions: H1---documentation markers and selected Python \texttt{doctest} import lines; H2---comment-only lines; and H3---additional documentation patterns, including cross-references and version notes. Each filter requires a matching documentation or comment pattern and rejects specified code-like patterns, including recognized algorithm names followed by \texttt{=}, \texttt{(}, or \texttt{[}. A matching filter emits a dismissal proposal; otherwise, it makes no proposal. The filters alone cannot dismiss a candidate.

\textbf{Stage 3: role-based LLM review.} Three reviewers use the same LLM model in separate requests, with different briefs: (1) classical cryptography, including primitives, wrappers, and aliases, (2) quantum threats to confidentiality and authentication, including the limits of hybrid composition, and (3) policy and standards, including scope and evidence limits. Each reviewer sees neither the others' answers nor the labels, and returns \textsc{true}, \textsc{false} or \unk{} with source-based evidence from a bounded context (i.e., six lines either side). 

\textbf{Stage 4: source-based verification.} The checker evaluates dismissal through two routes: (1) pre-review checking without LLM review, including heuristic proposals and Python source checks, and (2) unanimous negative judgments from the review panel. In both routes, the checker reconstructs the required facts from source code and either issues a certificate or reports why the obligation could not be proved. Unless a pre-review certificate authorizes dismissal, unanimous positive judgments produce \textsc{true}, whereas disagreement, an explicit \unk{}, or incomplete review produces \unk{}. Both outcomes retain the candidate. Unanimous negative judgments
produce \textsc{false} only when source verification succeeds; otherwise, the final answer is \unk{} and the candidate is retained.

Table~\ref{tab:contracts} lists the implemented source-based verification. Only Python reachability uses a Satisfiability Modulo Theories (SMT) solver: supported assignments and branch conditions in loop-free code are translated into Z3 4.15.4 constraints~\cite{de2008z3}, and dismissal requires every incoming path to be unsatisfiable. A successful check produces a \emph{certificate}, a structured record of the checked property, source and relevant dependency hashes, result and assumptions, which the decision policy checks before permitting dismissal. Certificates are conditional on the declared source and library assumptions. For example, hash-size checks assume that the provider query performs no public-key operation. %

\section{Experimental Settings}
\label{sec:design}

\textbf{Corpus.} We evaluate 654 annotated items: 602 historical source occurrences and 52 NoisePQC++ questions. The historical occurrences carry labels inherited from Shaw's study~\cite{shaw2026auditing} across five repositories: \texttt{python-rsa}, \texttt{python-ecdsa}, \texttt{python-jose}, \texttt{node-jsonwebtoken}, and \texttt{bc-java}. They comprise 298 reference positives and 304 negatives (188 test-context, 110 contextual, and 6 safe-reference). The set covers signatures, symmetric/weak cryptography, and public-key operations, providing an occurrence-triage benchmark beyond encryption alone. Labels follow Shaw's convention, under which test-context occurrences are negatives; for migration planning, such code may still require changes, so we also report results excluding them.

A feasibility pilot on the NoisePQC++ implementation~\cite{ahmed2026noisepqc} uses 36 component questions (23 positive and 13 negative) and 16 classical and post-quantum configuration questions (14 positive and 2 negative). Positive component labels cover classical public-key functionality, PQC mitigation, and shared cryptographic support. We report the historical and NoisePQC++ results separately because their labels represent different properties. This pilot assesses an existing implementation; it does not measure the outcomes of completed migrations. Its hybrid configuration is reserved for future evaluation.

\textbf{Baselines.}
We compare \tool{} with three LLM-based baselines and a symbolic-only baseline on the same evaluation items. Retain-all additionally provides a trivial reference policy that keeps every lexical candidate. Shaw-QSCA~\cite{shaw2026auditing} uses a single LLM reviewer. On the historical set, it dismisses negative judgments and positive judgments below the inherited confidence threshold of 0.6. Hirsch-PQC-Vote~\cite{hirsch2026packages} combines one raw judgment from each of four models without applying that confidence threshold. It returns \textsc{true} or \textsc{false} when the corresponding label receives at least three votes, and \unk{} otherwise. The pure multi-agent baseline aggregates the same role judgments used by \tool{}, requiring unanimous agreement for an explicit answer, but omitting both source-verification routes. The symbolic-only baseline applies every applicable source-obligation contract (Table~\ref{tab:contracts}), bypassing heuristics and LLMs. A verified negative certificate yields \textsc{false}; otherwise the result is \unk{} and retained. No positive-certifying rule, reference label, or saved LLM answer is used.

To assess sensitivity to model choice, we evaluate each single-model method separately with \texttt{gpt-6.1-sol} (Sol), \texttt{gpt-6-astra} (Astra), \texttt{claude-opus-5-5} (Opus), and \texttt{claude-sonnet-5-5} (Sonnet). Hirsch-PQC-Vote instead forms one ensemble across these four models.

\textbf{Metrics.} We evaluate retention decisions separately from explicit answers. For precision, recall, and F1, both \textsc{true} and \unk{} retain an item, whereas \textsc{false} dismisses it. An item retained with \unk{} therefore counts as a TP if its reference label is positive and as an FP otherwise. Workload reduction is the fraction of candidates dismissed.

For historical occurrences, we additionally report \emph{answer coverage}, the fraction of all cases receiving an explicit \textsc{true}/\textsc{false} answer. For NoisePQC++, we report correct explicit answer counts and unresolved counts. \emph{Exact-answer accuracy} is the correct explicit answer count divided by the evaluation-set size. An incorrect explicit answer contributes to coverage but not accuracy. Cases answered \unk{} remain in the denominators but contribute to neither numerator.

\section{Experimental Results}
\label{sec:results}

\begin{table}[t]
\caption{Comparison on the 602 labeled occurrences. Single-model rows use Sol; Hirsch-PQC-Vote is one cross-model ensemble. $^\dagger$Excluding the 188 test-context negatives ($n{=}414$), following the protocol of~\cite{shaw2026auditing}; recall is unchanged because no positive is test-context. P = precision, R = recall, D = workload reduction (\%), and Unr.\ = cases left explicitly unresolved and retained.}
\label{tab:primary}
\centering
\footnotesize
\setlength{\tabcolsep}{2.6pt}
\begin{tabular}{@{}lccccccc@{}}
\toprule
Method & P & R & F1 & P$^\dagger$ & F1$^\dagger$ & D & Unr. \\
\midrule
Retain-all       & 49.50 & 100.00 & 66.22 & 71.98 & 83.71 & 0.00 & 0 \\
Shaw-QSCA        & 52.80 & 88.59 & 66.17 & 74.16 & 80.73 & 16.94 & 0 \\
Hirsch-PQC-Vote  & 52.56 & 92.95 & 67.15 & 75.07 & 83.06 & 12.46 & 41 \\
Pure multi-agent & 50.53 & 96.31 & 66.28 & 72.66 & 82.83 & 5.65 & 59 \\
Symbolic-only    & 54.70 & 99.66 & 70.63 & 80.93 & 89.32 & 9.80 & 543 \\
\textbf{\tool{} (ours)} & \textbf{54.60} & \textbf{99.66} & \textbf{70.55}
                        & \textbf{80.71} & \textbf{89.19} & 9.63 & 75 \\
\bottomrule
\end{tabular}
\end{table}

Our experiments are designed around four RQs as follows. 

\textbf{RQ1: how does source-verified dismissal change triage?} As shown in Table~\ref{tab:primary}, retain-all yields 66.22\% F1 (83.71\% F1$^\dagger$); \tool{} improves F1 by about 4.3 points while dismissing one reference positive. \tool{} raises recall over Shaw-QSCA from 88.59\% to 99.66\% (297/298 rather than 264/298), with precision rising from 52.80\% to 54.60\%. Against Hirsch-PQC-Vote,  it adds 6.71 points of recall, 2.04 of precision, and 3.40 of F1. Excluding test-context negatives yields 80.71\% precision and 89.19\% F1 at unchanged recall, illustrating label-convention sensitivity. For each LLM, \tool{} and the pure multi-agent baseline use the same 1{,}806 role judgments (3 roles $\times$ 602 occurrences), allowing comparison of their decision policies with reviewer outputs held fixed. Relative to this baseline, source-verified dismissal yields net gains of 7--23 retained reference positives and 12--36 fewer retained negatives across the four evaluated LLMs, improving F1 by 3.96--4.66 percentage points (Table~\ref{tab:comparison}). These gains accompany an increase in explicitly unresolved cases from 59 to 75 relative to the Sol pure multi-agent baseline (Table~\ref{tab:primary}); all unresolved cases remain retained for review (RQ3). Symbolic-only achieves comparable F1 (70.63\%), but leaves all 297 retained reference positives \unk{}. Its 9.80\% answer coverage leaves 90.20\% of cases for further assessment, whereas \tool{} with Sol answers 87.54\% explicitly.

\begin{table}[t]
\caption{Results on the 602 labeled occurrences. F1 and answer coverage (Cov.) are percentages. $\Delta$TP and $\Delta$FP are net changes from the pure multi-agent panel to \tool{}, using identical role judgments. Coverage is reported for \tool{}.}
\label{tab:comparison}
\centering
\footnotesize
\setlength{\tabcolsep}{3pt}
\begin{tabular}{@{}lrrrrrr@{}}
\toprule
Model & $\Delta$TP & $\Delta$FP
      & Shaw-QSCA & Multi-Agent & \tool{} & Cov. \\
\midrule
Sol    & $+10$ & $-34$ & 66.17 & 66.28
       & \textbf{70.55} & 87.54 \\
Astra  & $+14$ & $-31$ & 66.42 & 65.89
       & \textbf{70.55} & 83.22 \\
Opus   & $+23$ & $-12$ & 64.93 & 65.94
       & \textbf{70.55} & 77.24 \\
Sonnet & $+7$  & $-36$ & 67.91 & 66.59
       & \textbf{70.55} & 85.05 \\
\bottomrule
\end{tabular}
\end{table}

\textbf{RQ2: how sensitive is \tool{} to LLM choice?} Table~\ref{tab:comparison} compares the four evaluated LLM configurations. For \tool{}, all four retain the same 544 historical occurrences, yielding $TP=297$, $FP=247$, $FN=1$, and $TN=57$, with F1 of 70.55\%. Their explicit answers nevertheless differ: answer coverage ranges from 77.24\% to 87.54\%. Thus, retention decisions are unchanged across these configurations on this benchmark, while the proportion of resolved cases varies.

\textbf{RQ3: how many cases remain for review?} Raw scanning retains all 602 historical occurrences. With Sol, \tool{} retains 544 for review and dismisses 58 cases: 9.63\% workload reduction. This modest reduction does not establish scalability to the larger unlabeled inventory. Compared with Shaw-QSCA, \tool{} retains 33 more reference positives and 11 more false positives, reducing false negatives from 34 to one. Its 75 \unk{} answers (32 reference positives and 43 negatives) are included in the 544 retained items; they leave 12.46\% of cases unresolved. Symbolic-only retains 543 items, all \unk{}: 297 reference positives and 246 negatives requiring further human or automated assessment. It explicitly answers 59/602 cases.

\textbf{RQ4: what is the LLM cost?} On the 602 historical occurrences, recorded multi-agent costs are \$4.82 for Sol and \$16.77 for Opus. Despite its higher cost, Opus achieves 65.94\% F1, compared with Sol's 66.28\%. With source-verified dismissal, \tool{} and symbolic-only achieve 70.55\% and 70.63\% F1, respectively, without additional LLM requests.

\textbf{C++ feasibility pilot.} On the 36 NoisePQC++ component questions, \tool{} gives 36/36 correct explicit answers with Sol/Astra, 35/36 with Opus and 34/36 with Sonnet, matching the pure multi-agent decisions. Certificates authorize 13 component dismissals with Sol/Astra, plus two configuration dismissals. All 23 positive components remain retained. All LLM-based methods answer 16/16 configuration questions correctly. Symbolic-only certifies 13 component and two configuration negatives, leaving the 23 and 14 positives, respectively, \unk{}. This pilot supports bounded C++ checking and motivates broader contracts and independent evaluation (details in the artifacts).

\textbf{Limitations.}
First, the 602 historical occurrences are a selected labeled sample. The C++ pilot uses one NoisePQC++ implementation for contract development with annotations available; independent validation with frozen contracts is future work. Each configuration ran once, and errors may be correlated across cases and models. The comparison with the pure multi-agent baseline holds
LLM role judgments fixed, but adds source checking that can inspect code beyond the reviewers' bounded snippets. It therefore does not isolate the effect of symbolic reasoning from that of additional source context. Historical dismissals use lexical/API checks; broader studies will assess post-review and solver contributions and whether higher answer coverage reduces developer effort. Second, source-based checking depends on restricted constructs and explicit library and execution assumptions. The historical false negative illustrates target-unit misalignment: the matched RSA token in a trailing comment passes its lexical check, while the inherited positive label concerns broader context. A local source fact must therefore be aligned with the engineering question. Lastly, we evaluate alert triage, not completed migrations: a successful source check does not establish application or protocol security.

\section{Future Plans}
\label{sec:future}

First, \tool{} currently certifies only a subset of dismissals. We will investigate obligation adequacy: which triage judgments reduce to checkable source facts, and under what conditions those facts justify dismissing the reported finding. We will extend contracts to cover key sizes, modes, curves, and project-specific migration requirements, and use controlled source changes to test both contract validity and target-unit alignment. We will also investigate certificates for positive findings, beginning with scoped proofs that a quantum-vulnerable key operation is reachable, so that retention can carry explicit supporting evidence.

Second, we will investigate whether separating proposal from dismissal authority provides a general foundation for LLM-assisted static analysis. We will freeze C++ contracts before evaluating held-out repositories with independent annotation, and compare the complete method with LLM reviewers given the same source context available to the checkers. Repeated runs will assess decision stability. Finally, we will explore extending certification to hybrid PQC migration, evaluating which obligations can establish relevant properties of interface compatibility, key handling, and error handling.

\section{Conclusion}

\tool{} separates semantic review from source-based authority to dismiss migration alerts. On 602 historical occurrences, it retains 297 of 298 reference positives. Compared with pure multi-agent baselines using identical role judgments, it improves F1 by 3.96--4.66 percentage points across four LLMs. At comparable F1, \tool{} with Sol raises answer coverage from symbolic-only's 9.80\% to 87.54\%. These results support source-verified dismissal as a promising approach to migration triage, while motivating broader checks, independent evaluation, and evaluation of proposed migration changes. A replication package is available on Zenodo (\url{https://doi.org/10.5281/zenodo.23525251}).

\bibliographystyle{IEEEtran}
\bibliography{main-refs}

@article{shor1999polynomial,
  title={Polynomial-time algorithms for prime factorization and discrete logarithms on a quantum computer},
  author={Shor, Peter W},
  journal={SIAM Review},
  volume={41},
  number={2},
  pages={303--332},
  year={1999},
  publisher={SIAM}
}

@article{zhang2020quantum,
  title={Quantum advantage and the {Y2K} bug: A comparison},
  author={Zhang, Lei and Miranskyy, Andriy and Rjaibi, Walid},
  journal={IEEE Software},
  volume={38},
  number={2},
  pages={80--87},
  year={2021},
  publisher={IEEE},
  doi={10.1109/MS.2020.2985321}
}

@article{hasan2024framework,
  title={A framework for migrating to post-quantum cryptography: Security dependency analysis and case studies},
  author={Hasan, Khondokar Fida and Simpson, Leonie and Baee, Mir Ali Rezazadeh and Islam, Chadni and Rahman, Ziaur and Armstrong, Warren and Gauravaram, Praveen and McKague, Matthew},
  journal={IEEE Access},
  volume={12},
  pages={23427--23450},
  year={2024},
  publisher={IEEE}
}

@article{zhang2023making,
  title={Making existing software quantum safe: A case study on {IBM Db2}},
  author={Zhang, Lei and Miranskyy, Andriy and Rjaibi, Walid and Stager, Greg and Gray, Michael and Peck, John},
  journal={Information and Software Technology},
  volume={161},
  pages={107249},
  year={2023},
  publisher={Elsevier}
}

@inproceedings{widyasari2026let,
  title={Let the trial begin: A mock-court approach to vulnerability detection using {LLM}-based agents},
  author={Widyasari, Ratnadira and Weyssow, Martin and Irsan, Ivana Clairine and Ang, Han Wei and Liauw, Frank and Ouh, Eng Lieh and Shar, Lwin Khin and Kang, Hong Jin and Lo, David},
  booktitle={Proceedings of the 2026 IEEE/ACM 48th International Conference on Software Engineering},
  pages={1030--1042},
  year={2026}
}

@inproceedings{wang2026vulagent,
  title={{VulAgent}: Hypothesis-Validation Driven Multi-Agent Architecture for Vulnerability Detection},
  author={Wang, Ziliang and Li, Ge and Li, Jia and Zhu, Hao and Jin, Zhi},
  booktitle={Findings of the Association for Computational Linguistics: ACL 2026},
  pages={18598--18616},
  year={2026}
}

@article{ahmed2026noisepqc,
  title={{NoisePQC++}: A Unified {NIST}-Compliant {PQC} and Hybrid-{PQC} Implementation of the {Noise} Protocol},
  author={Ahmed, Nadeem and Gangopadhyay, Aryya and Zhang, Lei},
  journal={arXiv preprint arXiv:2608.00954},
  year={2026}
}

@inproceedings{de2008z3,
  title={{Z3}: An efficient {SMT} solver},
  author={De Moura, Leonardo and Bj{\o}rner, Nikolaj},
  booktitle={International conference on Tools and Algorithms for the Construction and Analysis of Systems},
  pages={337--340},
  year={2008},
  organization={Springer}
}

@inproceedings{ahmed2025survey,
  title={A survey of post-quantum cryptography support in cryptographic libraries},
  author={Ahmed, Nadeem and Zhang, Lei and Gangopadhyay, Aryya},
  booktitle={2025 IEEE International Conference on Quantum Computing and Engineering (QCE)},
  volume={1},
  pages={906--917},
  year={2025},
  organization={IEEE}
}

@inproceedings{bfcbom2026,
  title={{BF-CBOM}: {U}ncovering cryptographic assets through comparative {CBOM} analysis at scale},
  author={B{\"o}gli, Roman and Spieler, Jonas and Kehrer, Timo},
  booktitle={Proceedings of the 2026 34th IEEE/ACM International Conference on Program Comprehension},
  pages={463--467},
  year={2026}
}

@article{hidden2026,
  title={Hidden Ciphers and Where to Find Them: Static Discovery and Assessment of Cryptographic Assets in Software},
  author={N{\"a}ther, Christian and Hirsch, Eduard},
  journal={arXiv preprint arXiv:2608.04857},
  year={2026}
}

@article{pallares2026,
  title={Empirical Evaluation of Large Language Models for Migration of Code Fragments to Post-Quantum Cryptography},
  author={de Bonrostro, Javier Pallar{\'e}s and Gonz{\'a}lez-Tablas, Ana I and Vasco, Mar{\'\i}a Isabel Gonz{\'a}lez},
  journal={arXiv preprint arXiv:2606.07341},
  year={2026}
}

@inproceedings{cryptoscope2026,
  title={{CryptoScope}: Utilizing large language models for automated cryptographic logic vulnerability detection},
  author={Li, Zhihao and Ji, Zimo and Zheng, Tao and Ren, Hao and Lan, Xiao},
  booktitle={International Conference on Pattern Recognition},
  pages={600--615},
  year={2026},
  organization={Springer}
}

@inproceedings{mehl2026readiness,
  title={{PQC}-Readiness of Open-Source Software: An Empirical Study},
  author={Mehl, Lukas},
  booktitle={20th International Symposium on Empirical Software Engineering and Measurement (ESEM 2026)},
  pages={53--1},
  year={2026},
  organization={Schloss Dagstuhl--Leibniz-Zentrum f{\"u}r Informatik}
}

@article{erlemann2026readiness,
  title={Full-stack knowledge graph and {LLM} framework for post-quantum cyber readiness},
  author={Erlemann, Rasmus and Morris, Charles Colyer and Sathe, Sanjyot},
  journal={arXiv preprint arXiv:2601.03504},
  year={2026}
}

@techreport{fips203,
  author       = {{National Institute of Standards and Technology}},
  title        = {{Module-Lattice-Based Key-Encapsulation Mechanism Standard}},
  institution  = {National Institute of Standards and Technology},
  number       = {FIPS 203},
  year         = {2024},
  doi          = {10.6028/NIST.FIPS.203}
}

@techreport{fips204,
  author       = {{National Institute of Standards and Technology}},
  title        = {{Module-Lattice-Based Digital Signature Standard}},
  institution  = {National Institute of Standards and Technology},
  number       = {FIPS 204},
  year         = {2024},
  doi          = {10.6028/NIST.FIPS.204}
}

@techreport{fips205,
  author       = {{National Institute of Standards and Technology}},
  title        = {{Stateless Hash-Based Digital Signature Standard}},
  institution  = {National Institute of Standards and Technology},
  number       = {FIPS 205},
  year         = {2024},
  doi          = {10.6028/NIST.FIPS.205}
}

@techreport{nistir8547,
  author       = {Moody, Dustin and Perlner, Ray and Regenscheid, Andrew and
                  Robinson, Angela and Cooper, David},
  title        = {{Transition to Post-Quantum Cryptography Standards}},
  institution  = {National Institute of Standards and Technology},
  number       = {NIST IR 8547 ipd (Initial Public Draft)},
  year         = {2024},
  doi          = {10.6028/NIST.IR.8547.ipd},
  note1         = {Draft; proposes deprecation of quantum-vulnerable public-key
                  algorithms after 2030 and disallowance after 2035}
}

@techreport{cnsa20,
  author       = {{National Security Agency}},
  title        = {{Commercial National Security Algorithm Suite 2.0}},
  institution  = {National Security Agency},
  year         = {2022},
  note1         = {Cybersecurity Information Sheet, PP-22-1338, version 1.0}
}

@techreport{nsm10,
  author       = {{The White House}},
  title        = {{National Security Memorandum 10: Promoting United States
                  Leadership in Quantum Computing While Mitigating Risks to
                  Vulnerable Cryptographic Systems}},
  institution  = {The White House},
  year         = {2022}
}

@article{naether2024slr,
  title={Migrating software systems toward post-quantum cryptography---a systematic literature review},
  author={N{\"a}ther, Christian and Herzinger, Daniel and Gazdag, Stefan-Lukas and Stegh{\"o}fer, Jan-Philipp and Daum, Simon and Loebenberger, Daniel},
  journal={IEEE Access},
  volume={12},
  pages={132107--132126},
  year={2024},
  publisher={IEEE}
}

@inproceedings{zhang2026vision,
  title={Toward quantum-safe software engineering: A vision for post-quantum cryptography migration},
  author={Zhang, Lei},
  booktitle={Proceedings of the 2026 IEEE/ACM 48th International Conference on Software Engineering},
  pages={402--403},
  year={2026}
}

@article{rattanavipanon2024toolchain,
  title={A toolchain for assisting migration of software executables towards post-quantum cryptography},
  author={Rattanavipanon, Norrathep and Suaboot, Jakapan and Werapun, Warodom},
  journal={IEEE Access},
  volume={13},
  pages={4368--4380},
  year={2024},
  publisher={IEEE}
}

@article{alquwayfili2026agents,
  title={Can Coding Agents Migrate to Post-Quantum Cryptography?},
  author={Abdulmalik Alquwayfili},
  journal={arXiv preprint arXiv:2512.12989},
  year={2026}
}

@article{strauss2025mobile,
  title={Assessing and Enhancing Quantum Readiness in Mobile Apps},
  author={Strauss, Joseph and Upadhyay, Krishna and Siddique, AB and Baggili, Ibrahim and Farooq, Umar},
  journal={arXiv preprint arXiv:2506.00790},
  year={2025}
}

@article{campbell2026debt,
  title={Agentic Cryptographic Debt: Repository-Level Measurement of Post-Quantum Migration Regression Under Autonomous {AI} Software Development},
  author={Campbell, Robert},
  journal={Computers},
  volume={15},
  number={9},
  pages={625},
  year={2026},
  publisher={MDPI}
}

@article{zelenovic2026discovery,
  title={Post-Quantum Discovery as a Governance Capability: Evidence-Based Cryptographic Visibility and Exposure Prioritisation in a Critical Service Provider},
  author={Zelenovi{\'c}, Jelena and Taghizadeh, Leila and Pena-Gonzalez, Edoardo and G{\'o}mez Garc{\'i}a, Jaime and Preneel, Bart},
  journal={arXiv preprint arXiv:2605.16549},
  year={2026}
}

@inproceedings{hess2026cbom,
  title={The Anatomy of Cryptography Bills of Materials: Standardization and Practice in {CycloneDX}},
  author={Hess, Basil},
  booktitle={International Workshop on Migration and Agility in Cryptographic Systems},
  pages={1--19},
  year={2026},
  organization={Springer}
}

@article{hirsch2026packages,
  title={Detecting Cryptographically Relevant Software Packages with Collaborative {LLMs}},
  author={Hirsch, Eduard and Raab, Kristina and Bauer, Tobias J and Loebenberger, Daniel},
  journal={arXiv preprint arXiv:2603.07204},
  year={2026}
}

@article{kruger2018crysl,
  title={{CrySL}: An extensible approach to validating the correct usage of cryptographic {APIs}},
  author={Kr{\"u}ger, Stefan and Sp{\"a}th, Johannes and Ali, Karim and Bodden, Eric and Mezini, Mira},
  journal={IEEE Transactions on Software Engineering},
  volume={47},
  number={11},
  pages={2382--2400},
  year={2019},
  publisher={IEEE}
}

@inproceedings{rahaman2019cryptoguard,
  title={{CryptoGuard}: High precision detection of cryptographic vulnerabilities in massive-sized {Java} projects},
  author={Rahaman, Sazzadur and Xiao, Ya and Afrose, Sharmin and Shaon, Fahad and Tian, Ke and Frantz, Miles and Kantarcioglu, Murat and Yao, Danfeng},
  booktitle={Proceedings of the 2019 ACM SIGSAC Conference on Computer and Communications Security},
  pages={2455--2472},
  year={2019}
}

@article{xia2025beyond,
  title={Beyond static pattern matching? {R}ethinking automatic cryptographic {API} misuse detection in the era of {LLMs}},
  author={Xia, Yifan and Xie, Zichen and Liu, Peiyu and Lu, Kangjie and Liu, Yan and Wang, Wenhai and Ji, Shouling},
  journal={Proceedings of the ACM on Software Engineering},
  volume={2},
  number={ISSTA},
  pages={113--136},
  year={2025},
  publisher={ACM, New York, NY, USA}
}

@inproceedings{baek2024cryptollm,
  title={{CryptoLLM}: Harnessing the power of {LLMs} to detect cryptographic {API} misuse},
  author={Baek, Heewon and Lee, Minwook and Kim, Hyoungshick},
  booktitle={European Symposium on Research in Computer Security},
  pages={353--373},
  year={2024},
  organization={Springer}
}

@article{shaw2026auditing,
  title={Quantum-Safe Code Auditing: {LLM}-Assisted Static Analysis and Quantum-Aware Risk Scoring for Post-Quantum Cryptography Migration},
  author={Shaw, Animesh},
  journal={arXiv preprint arXiv:2604.00560},
  year={2026}
}

@inproceedings{wang2024llmsan,
  title={Sanitizing large language models in bug detection with data-flow},
  author={Wang, Chengpeng and Zhang, Wuqi and Su, Zian and Xu, Xiangzhe and Zhang, Xiangyu},
  booktitle={Findings of the Association for Computational Linguistics: EMNLP 2024},
  pages={3790--3805},
  year={2024}
}

@article{du2025llm4pfa,
  title={Minimizing False Positives in Static Bug Detection via {LLM}-Enhanced Path Feasibility Analysis},
  author={Du, Xueying and Yu, Kai and Wang, Chong and Zou, Yi and Deng, Wentai and Ou, Zuoyu and Peng, Xin and Zhang, Lingming and Lou, Yiling},
  journal={arXiv preprint arXiv:2506.10322},
  year={2025}
}

@inproceedings{du2026industry,
  title={Reducing false positives in static bug detection with {LLMs}: An empirical study in industry},
  author={Du, Xueying and Feng, Jiayi and Zou, Yi and Xu, Wei and Ma, Jie and Zhang, Wei and Liu, Sisi and Peng, Xin and Lou, Yiling},
  booktitle={Proceedings of the IEEE/ACM 48th International Conference on Software Engineering: Software Engineering in Practice},
  pages={716--727},
  year={2026}
}

@article{guo2025repoaudit,
  title={{RepoAudit}: An autonomous {LLM}-agent for repository-level code auditing},
  author={Guo, Jinyao and Wang, Chengpeng and Xu, Xiangzhe and Su, Zian and Zhang, Xiangyu},
  journal={arXiv preprint arXiv:2501.18160},
  year={2025}
}

@inproceedings{wu2024lemur,
  title={Lemur: Integrating large language models in automated program verification},
  author={Wu, Haoze and Barrett, Clark and Narodytska, Nina},
  booktitle={International Conference on Learning Representations},
  volume={2024},
  pages={2968--2978},
  year={2024}
}

@article{wang2026nesa,
  title={{NESA}: Relational Neuro-Symbolic Static Program Analysis},
  author={Wang, Chengpeng and Gao, Yifei and Zhang, Wuqi and Liu, Xuwei and Guo, Jinyao and Zheng, Mingwei and Shi, Qingkai and Zhang, Xiangyu},
  journal={Proceedings of the ACM on Software Engineering},
  volume={3},
  number={FSE},
  pages={3486--3509},
  year={2026},
  publisher={ACM, New York, NY, USA}
}

\end{document}